\documentclass[aps,physrev,preprint,superscriptaddress,floatfix]{revtex4}
\usepackage[T1]{fontenc}

\usepackage{graphicx}
\usepackage{amsmath}
\usepackage{amssymb}
\usepackage{bm}
\usepackage[dvipsnames]{xcolor}
\newcommand{\ts}[1]{#1}

\begin{document}


\title{Phase separation on fluctuating fluid membranes: interplay of osmotic tension and polymer grafting}


\author{Shunsuke Yamazaki\textsuperscript{\textdaggerdbl}}
\affiliation{School of Materials Science, Japan Advanced Institute of Science and Technology, Nomi City, Ishikawa 923-1292, Japan}

\author{Naoki Iso\textsuperscript{\textdaggerdbl}}
\affiliation{Department of Physical Sciences, Aoyama Gakuin University, 5-10-1 Fuchinobe, Chuo-ku, Sagamihara-shi, Kanagawa 252-5258, Japan}

\author{Kota Fukuishi}
\affiliation{School of Materials Science, Japan Advanced Institute of Science and Technology, Nomi City, Ishikawa 923-1292, Japan}

\author{Takahiro Sakaue}
\email[Corresponding author: ]{sakaue@phys.aoyama.ac.jp}
\affiliation{Department of Physical Sciences, Aoyama Gakuin University, 5-10-1 Fuchinobe, Chuo-ku, Sagamihara-shi, Kanagawa 252-5258, Japan}

\author{Tsutomu Hamada}
\email[Corresponding author: ]{t-hamada@jaist.ac.jp}
\affiliation{School of Materials Science, Japan Advanced Institute of Science and Technology, Nomi City, Ishikawa 923-1292, Japan}

\def\thefootnote{\textdaggerdbl}\footnotetext{Equally contributed}\def\thefootnote{\arabic{footnote}}



\date{\today}

\begin{abstract}
We investigate phase separation within fluid lipid
membranes subjected to thermal fluctuations in an effort to clarify the
impact of osmotic tension and surface crowding. 
Using polymer-grafted
ternary lipid vesicles, our experiments quantitatively demonstrate that membrane tension
enhances phase separation into order-disorder coexistence, while membrane
crowding counteracts it within the same experimental system. 
We theoretically show that a minimal model that incorporates
an ordering phase transition and membrane fluctuations qualitatively captures
the experimentally observed features, pinpointing the role of tension in shifting
the order-disorder transition temperature through suppression of membrane
fluctuations.
Extension of the model to polymer-grafted membranes predicts the crowding-induced suppression of phase separation.
The combined experimental and theoretical results provide a simple physical picture for the interplay between membrane tension and polymer grafting in the regulation of phase separation on fluctuating fluid membranes.
\end{abstract}


\maketitle

\section{introduction}
Self-assembling molecular systems found in living organisms undergo
mesoscopic physical phenomena such as phase separation. Within cell
membranes, phase-separated ordered domains associated with biological functions are formed in disordered surroundings
\cite{Simons1997,Lingwood2010}. Living cells regulate such two-dimensional phase separation under
isothermal conditions, and understanding the underlying physical mechanism remains an
important issue \cite{Levental2020}.
Phase separation phenomenology is often described by the Flory-Huggins
theory, which accounts for the interplay between the mixing entropy 
and the interaction energy \cite{huggins_properties_1942, flory_thermodynamics_1942}. However, lipid membranes possess several unique features, the phase separation within which cannot be
adequately captured solely by the Flory-Huggins free energy. First,
lipid membranes exhibit the coexistence of ordered and disordered
phases, reflecting a coupling between the order-disorder transition and
phase separation analogous to that found in mixtures containing liquid-crystals
\cite{Matsuyama1996,P.G.Gennes1993,Brochard1984,Komura2004}. Second, lipid membranes are fluid interfaces subjected to
thermal fluctuations. Their fluctuation spectrum is controlled by the
bending modulus and the membrane tension \cite{Safran2018},
which influence various membrane functions, such as contact between
two neighboring membranes \cite{Helfrich1978}, behavior of inclusions \cite{Netz1997} and
intracellular positioning \cite{Kuroda2023}. However, how the membrane ordering and thermal fluctuations collectively influence membrane phase behavior has yet to be clarified.

Artificial bilayer membranes, such as
multicomponent giant vesicles (GVs), have been actively used to study
phase separation within lipid membranes \cite{Baumgart2003,Veatch2002,Hamada2024,Nakazawa2025}.
Recently, it was revealed that osmotic tension induces membrane phase
separation under several experimental conditions in GVs \cite{Hamada2011,Wongsirojkul2020,Yamazaki2026,Knop2023,Oglecka2014}.
Such osmotic responses have also been observed in living cells \cite{Colom2018}, where membrane tension is associated with the regulation of various cellular processes, including ion-channel gating, cell division
and metabolism. Together, these results highlight the importance of 
osmotic tension in regulating lateral organization in fluid lipid
membranes with functional consequences. From a physical perspective, Gordon et al. considered the free
energy of fluctuating membranes and proposed that the suppression of
membrane fluctuation by tension tends to enhance phase separation \cite{Gordon2008}.
In contrast, Uline et al. analyzed the influence of membrane tension on phase equilibria based on \ts{the thermodynamic consideration} and a molecular theory, \ts{and predicted that the tension reduces the phase separation temperature} \cite{uline_phase_2012}.
\ts{Although t}hese studies \ts{highlighted the membrane} tension as an important factor governing membrane phase behavior, \ts{the contradicting predictions indicate that the underlying mechanism has not been fully uncovered yet}.

In addition to membrane tension, membrane-bound macromolecules can also regulate membrane phase behavior through steric and entropic effects.
The polymer-grafted membranes are a simple model of crowded biological membrane surfaces \cite{Imam2017,Sakuma2024,Yanagosawa2012}.
Previous studies have shown that membrane crowding suppresses phase separation, and that the magnitude of this effect depends on the partitioning behavior and local concentration of crowding agents within membrane domains \cite{Imam2017,Zeno2016,Scheve2013}.
While membrane tension and membrane crowding have been studied individually, their interplay in regulating membrane phase behavior remains largely unexplored.

In this study, we investigated osmotic tension-induced phase separation
within polymer-grafted ternary lipid vesicles. 
By combining tension and surface crowding in
the same experimental system, we quantitatively characterize their competing influences on membrane phase separation.
To elucidate the physical mechanism at
work, we construct a simple phase separation model that incorporates the
lipid order-disorder transition under the influence of membrane shape
fluctuations.
This model explicitly introduces a tension-dependent fluctuation free-energy contribution derived from the membrane partition function.
The analysis of the model allows us to rationalize how the
osmotic tension affects the order-disorder transition through
suppression of membrane fluctuations, which in turn shifts the
miscibility phase boundary. We also show that the grafting polymer to a
fraction of lipids introduces an additional entropic contribution to the system, which
generally narrows the demixed region in the phase diagram. 
The combined experimental and theoretical results provide a simple physical picture for understanding the interplay between membrane tension and polymer grafting in the regulation of phase separation on fluctuating fluid membranes.

\section{Experimental Section}
\subsection{Experimental Methods}
\subsubsection*{Materials}
Dioleoyl phosphatidylcholine (DOPC), dipalmitoyl phosphatidylcholine (DPPC), cholesterol (Chol), and di-palmitoyl-sn-glycero-3-phosphoetanolamine-N-[methoxy(polyethlene-glycol)-2000] (DP-PEG), and di-oleyl-sn-glycero-3-phosphoetanolamine-N-[methoxy(polyethlene-glycol)-2000] (DO-PEG) were obtained from Avanti Polar Lipids. We used a fluorescence lipid, rhodamine-1,2-di-hexadecanoyl-sn-glycero-3-phosphoethanolamine (rho-PE, Invitrogen) that partitions into the Ld phase of the membrane. Ultrapure water was obtained using a Millipore Milli-Q purification system.

\subsubsection*{Vesicle preparation}
Giant vesicles (0.5 mM lipids with 0.5 mol \% rho-PE in 200 mM glucose solution) were prepared from dry lipid films using a prehydration method ~\cite{Wongsirojkul2020}. PEG-grafted lipids were introduced by replacing a lipid that has the same hydrophobic tails, i.e., DOPC/DPPC+DP-PEG/Chol or DOPC+DO-PEG/DPPC/Chol. Osmotic pressure was produced by gently mixing vesicle solution and ultrapure water at a volume ratio of 1:9 (v/v). The microscopic observations were conducted after the samples were incubated for 5 min.

\subsubsection*{Microscopic observations}
Vesicles were observed by fluorescence microscopy (Ti and Ti2, Nikon), and the images were recorded on a PC with a CMOS camera (ORCA-Flash, Hamamatsu). The diameter of the vesicles counted for analysis was $\approx 5\text{--}20~\mathrm{\mu m}$. Under our experimental condition, vesicle size did not substantially affect the phase separation. The temperature of the samples ($\pm 0.1 {}^\circ$C) was changed utilizing a microscope stage (Type 10021, Linkam Scientific). The observation started after the sample was set on the stage for 5 min at the desired temperature. The resulting data were fitting to the Sigmoidal Boltzmann function, as follows: $P=100/\left[ 1 + \exp \left\{ (T-T_m) / \alpha \right\} \right]$, where $P$ is the percentage of phase separation, $T_m$ is the miscibility temperature, and $\alpha$ is the slope of sigmoidal curve.

\subsection{Experimental Results}
Giant vesicles in 200 mM glucose were prepared using ternary lipid
systems, such as unsaturated lipid DOPC, saturated lipid DPPC and
cholesterol (Chol), together with PEG-grafted lipids. The
vesicles phase separate into a liquid-ordered (Lo) phase, which is rich
in DPPC and choresterol, and a liquid-disordered (Ld) phase, which is
rich in DOPC\cite{Baumgart2003,Veatch2002}. The phase diagram of the ternary DOPC/DPPC/Chol
vesicles is shown in Figure 1, where the dotted line shows a miscibility
boundary that separates two-phase and one-phase states at the control
condition. One-phase vesicles are in a Ld phase, and the surface of
two-phase vesicles are separated in the Ld and Lo phases (see
fluorescent images of vesicle in Fig. 1a, b and c).

\begin{figure}[h]
  \centering
  \includegraphics[width=8cm]{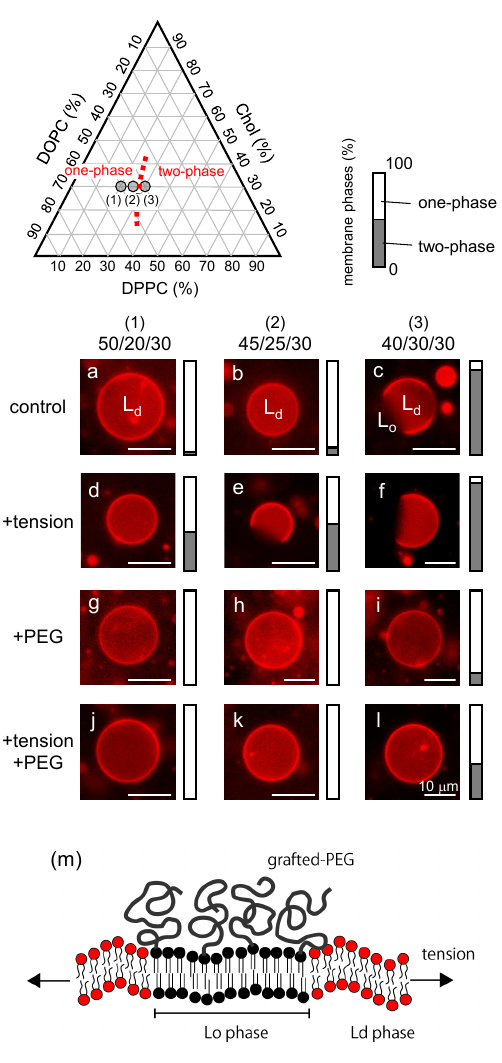}
  \caption{Changes in membrane phase behavior by osmotic tension and polymer
grafting. The dotted line in a phase diagram shows a miscibility
boundary that separates two-phase and one-phase states at room
temperature (approximately 25-28 ${}^\circ$C). The boundary line was obtained from the lipid-only ternary mixture before adding PEG-grafted lipids; the lipid dye concentration was 0.5 \%. Compositions 1, 2 and 3
correspond to DOPC/DPPC/Chol=50/20/30, 45/25/30 and 40/30/30,
respectively. Typical microscopic images (a-l) of GUVs together with the
percentage of one-phase and two-phase vesicles at each condition are
shown. The osmotic difference is $\Delta$c = 180 mM, and the fraction of
PEG-lipid (DP-PEG) is $u$\textsubscript{DP-PEG}=0.05. The number of vesicles
observed was $N$=90 (50/20/30, 45/25/30) and $N \ge$120
(40/30/30). (m) Schematics of the fluid membrane.}
  \label{fig_ex:fig1}
\end{figure}

We examined the phase behaviors of DOPC/DPPC/Chol=50/20/30, 45/25/30 and
40/30/30 vesicles close to the miscibility boundary. At 30\% Chol, an
increase in DPPC fraction produced the two-phase membranes (Fig. 1a, b
and c). When we applied osmotic tension ($\Delta$c = 180 mM), the percentage of
two-phase membranes increased (Fig. ~\ref{fig_ex:fig1}d, e and f), which is in agreement
with the previous studies\cite{Hamada2011, Wongsirojkul2020}. To investigate the effect of surface
crowding, we incorporated a PEG-grafted lipid (DP-PEG) with a PEG molecular
weight 2,000 into the lipid mixture at a molar fraction of
$u$\textsubscript{DP-PEG}=0.05. PEG-grafted lipids were introduced
by replacing a lipid that has the same hydrophobic tails, i.e.,
DOPC/DPPC/DP-PEG/Chol=50/15/5/30, 45/20/5/30 and 40/25/5/30. PEG-grafted
vesicles (Fig. ~\ref{fig_ex:fig1}g, h and i) tended to assume one-phase state in
comparing with PEG-free vesicles (Fig. ~\ref{fig_ex:fig1}a, b and c). The phase behavior
within PEG-grafted vesicles under tension was also shown in Fig. ~\ref{fig_ex:fig1}j, k
and l. Osmotic tension can enhance phase separation in PEG-grafted
vesicles (Fig. ~\ref{fig_ex:fig1}i and l). Figure 1m shows schematics of the fluid
membrane.

\begin{figure}[h]
  \centering
  \includegraphics[width=12cm]{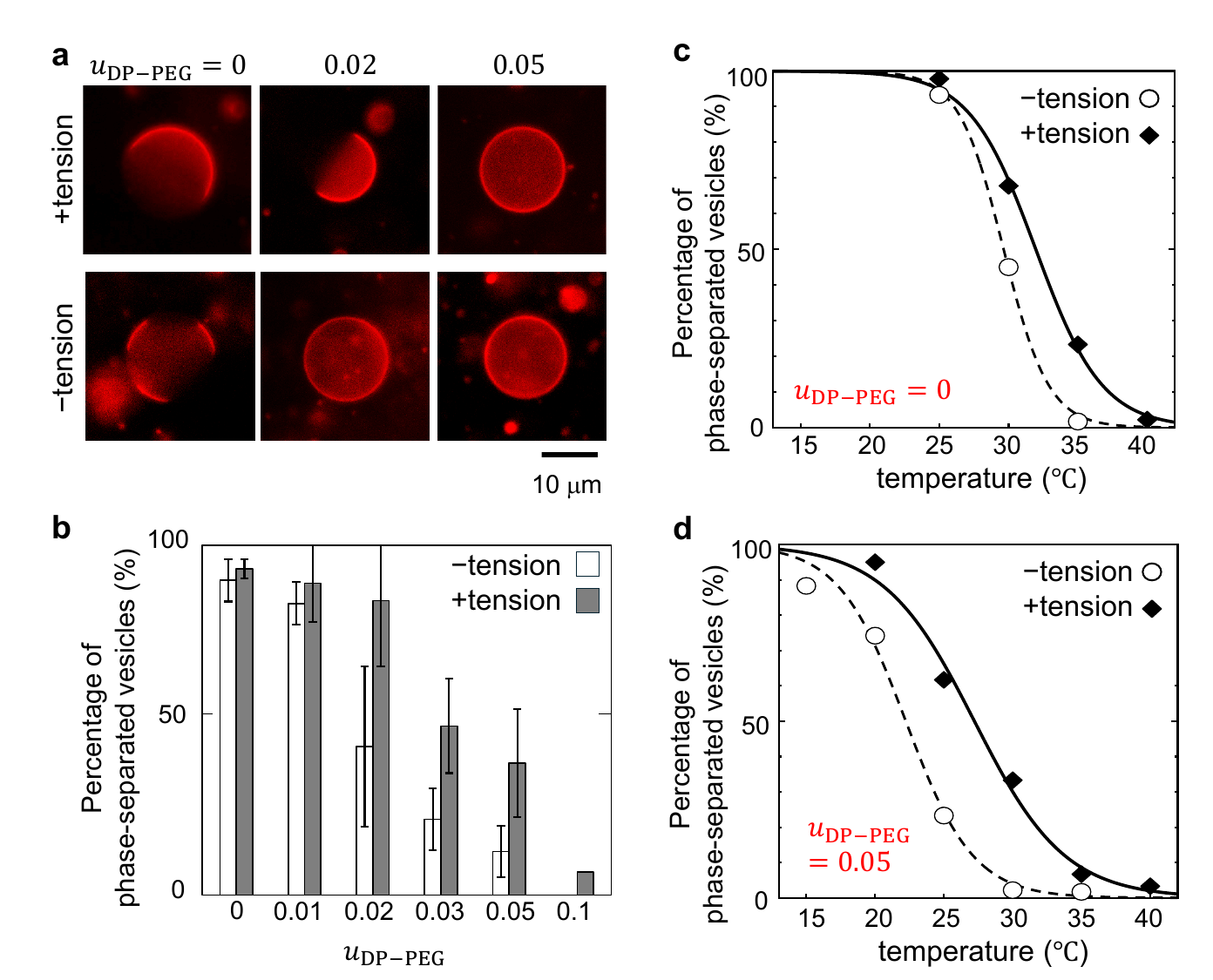}
  \caption{Phase separation of PEG-grafted
vesicles (DOPC/DPPC/Chol=40/30/30) before and after the application of
hypo-osmotic stress. (a) Typical microscopic images. (b) Percentage of
phase separation with and without osmotic tension as a function of the
PEG-lipid fraction $u$\textsubscript{DP-PEG} at room temperature
(approximately $25-28 {}^\circ$C). Error bars indicate standard deviation over independent experiments with 30 samples each (-tension: $n$ = 4, 4, 8, 4, 4, and 2 for $u$\textsubscript{DP-PEG} = 0, 0.01, 0.02, 0.03, 0.05, and 0.1, respectively. +tension: $n$ = 4, 4, 8, 6, 6, and 2 for $u$\textsubscript{DP-PEG} = 0, 0.01, 0.02, 0.03, 0.05, and 0.1, respectively.). (c, d) Shift of miscibility temperature by
osmotic tension in vesicles with $u$\textsubscript{DP-PEG} =0 (c)
and $u$\textsubscript{DP-PEG} =0.05 (d). The number of
vesicles observed was $N$=60-240 (b), $N$=60-90 (c) and
$N$=60-120 (d).}
  \label{fig_ex:fig2}
\end{figure}

Next, we focused on DOPC/DPPC/Chol=40/30/30 membranes and changed the
fraction of PEG-lipid to systematically investigate the surface crowding
effect on the osmotic-tension induced phase separation (Figs. ~\ref{fig_ex:fig2}a and b).
Without osmotic tension, the membranes tended to be homogenous at the
PEG-lipid fraction $u$\textsubscript{DP-PEG}$\ge$0.02. Under osmotic
tension, homogeneous membranes were observed at
$u$\textsubscript{DP-PEG}$\ge$0.03. While the phase separation was
suppressed with an increase in $u$\textsubscript{DP-PEG}, the
osmotic tension enhanced it in each $u$\textsubscript{DP-PEG}.

The osmotic tension-induced phase separation can be interpreted as a
shift of miscibility temperature by tension\cite{Wongsirojkul2020}. To quantify the
trend, we obtained the percentage of phase separation in vesicles with
$u$\textsubscript{DP-PEG}=0 (Fig. ~\ref{fig_ex:fig2}c) and
$u$\textsubscript{DP-PEG}=0.05 (Fig. ~\ref{fig_ex:fig2}d) as a function of
temperature. The fitted curve to the fraction of phase separation was
shifted to higher temperature by osmotic tension. It was clearly shown
that the addition of PEG-lipid decreased the miscibility temperatures.

\begin{figure}[h]
  \centering
  \includegraphics[width=6cm]{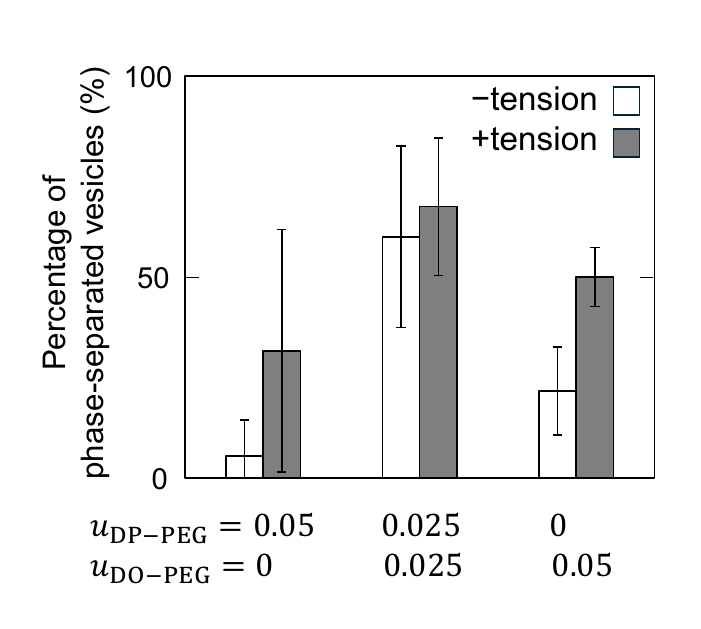}
  \caption{Percentage of phase-separated membranes with or without
osmotic tension in the presence of DP-PEG (fraction $u$\textsubscript{DP-PEG}) and/or DO-PEG (fraction $u$\textsubscript{DO-PEG}) at room
temperature (approximately $25-28 {}^\circ$C). The total mole fraction of
PEG-lipids was
$u$\textsubscript{DP-PEG}+$u$\textsubscript{DO-PEG}=0.05. The vesicles were DOPC/DPPC/Chol=40/30/30. Error bars indicate standard deviation over independent experiments with 30 samples each ($n$ = 6, 4, and 6 for $u$\textsubscript{DP-PEG} = 0.05, $u$\textsubscript{DP-PEG} = 0.025 / $u$\textsubscript{DO-PEG} = 0.025, and $u$\textsubscript{DO-PEG} = 0.05, respectively.)
The number of vesicles observed was $N=120-180$.}
  \label{fig_ex:fig3}
\end{figure}

Furthermore, we examined how
polymer-grafted lipids with different expected partitioning tendencies affect phase separation. We used two types
of molecules DP-PEG and DO-PEG, which differ in their hydrophobic part
of the base lipid. DP-PEG and DO-PEG are expected to partition into the
Lo and Ld phases, respectively \cite{Imam2017,Zeno2016}, and the Lo phase forms domains in the
matrix Ld phase under the present experimental condition. Figure ~\ref{fig_ex:fig3} shows the percentage of
phase-separated vesicles with DP-PEG (fraction $u$\textsubscript{DP-PEG}) and/or DO-PEG (fraction $u$\textsubscript{DO-PEG}) and the impact of
osmotic tension on it, where the total mole fraction of PEG-lipids was
$u$\textsubscript{DP-PEG}+$u$\textsubscript{DO-PEG}=0.05. It
was found that the suppression tendency of the phase separation under
the condition $u$\textsubscript{DP-PEG}=
$u$\textsubscript{DO-PEG} was weaker than other cases. This is
likely a consequence of lower degree of crowding in the phase
separated state. Similarly, comparing $u$\textsubscript{DP-PEG}=0.05 and
$u$\textsubscript{DO-PEG}=0.05 cases, the suppression tendency was weaker in the
latter case. This indicates that the polymer grafting suppresses the
phase separation more efficiently when grafted onto the domain forming
lipids. In each condition, the application of osmotic tension
increased the percentage of phase-separated vesicles, indicating its
robust effect in enhancing phase separation.

\section{Theoretical analysis}

In the following, we propose a minimal model to describe the osmotic
tension-induced phase separation in fluctuating fluid membranes. In Sec.~\ref{Osmotic},we first construct a model for lipids mixture without polymer
grafting. We then extend the model to incorporate the effect of polymer
grafting in Sec.~\ref{Graft}.
The model is intended to clarify the physical mechanisms governing phase separation in fluctuating membranes rather than to quantitatively reproduce a specific ternary lipid membrane. 

\subsection{Effect of osmotic tension on lipid phase separation}
\label{Osmotic}
We first describe the modeling strategy, and some assumptions involved
therein. The free energy in our model is a composite of a base free
energy $f_{0}$ for phase separation of lipids mixture and an
additional free energy $f_{m}$ to take into account the effect of
membrane fluctuation, which can be controlled by the osmotic tension.
\ts{The minimal requirement for the base free energy is its ability to exhibit the disorder-order transition and the phase separation; here we intentionally do not specify the nature of the ordered phase to keep the description simple.
Hence,} we assume that the membrane is composed of a binary
mixture of lipid A (= DPPC) and lipid B (=DOPC) \ts{without explicit inclusion of cholesterol}. \ts{Note that the actual ordered phase in the binary lipid mixture is the gel phase, but we call the ordered phase obtained in our model calculation Lo phase to match the terminology used in our experiment.  Given the qualitative nature of the model, one may at best consider that the role of cholesterol may be implicitly taken into account through the effective interaction between lipids. }

As a base model, accordingly, we adopt a model proposed
for saturated and unsaturated lipids mixtures \cite{Komura2004}. The
corresponding free energy (per lipid molecule) has two contributions:
$f_{0} = f_{FH} + f_{LD}$. The first one
\begin{align}
    f_{FH}(x) = T\lbrack x\ln x + (1 - x)\ln(1 - x)\rbrack + \chi x(1 - x)
    \label{eq:FH_energy}
\end{align}
is a standard Flory-Huggins free energy with an interaction parameter
$\chi$, where $x$ is the composition of lipid A, $T$ is the
temperature with Boltzmann constant assumed to be implicit. Second, with
the order parameter $\eta$, and constants $a_{2}',a_{3},a_{4}$, the
Landau-de Gennes free energy
\begin{align}
    f_{LD}(\eta,x) = \frac{a_{2}'}{2}\left( T - T^{*}(x) \right)\eta^{2} + \frac{a_{3}}{3}\eta^{3} + \frac{a_{4}}{4}\eta^{4}
    \label{eq:LD_energy}
\end{align}
describes the first-order transition from Ld to Lo phase. The reference
temperature $T^{*}(x)$ is expected to depend on the lipid composition.
Following \cite{Komura2004}, we assume the linear interpolation
$T^{*}(x) = xT_{A} + (1 - x)T_{B}$, where $T_{i}$ ($i = A,
B$) denotes reference temperature for single component lipid of type $i$.

The entropic contribution of membrane fluctuation is calculated as
\begin{align}
    f_{m}(\eta;\gamma) = \frac{\pi T}{8}\left\lbrack \frac{\gamma s_{0}}{\kappa(\eta)}\ln\left( \frac{\kappa(\eta) + \gamma s_{0}}{\gamma s_{0}} \right) + \ln\left( \kappa(\eta) + \gamma s_{0} \right) \right\rbrack
    \label{eq:membrane_fluctuation}
\end{align}
where $s_{0}$ is the average area per lipid, and we explicitly include
the interfacial tension $\gamma$ in the argument to emphasize its role
(the derivation is presented in Appendix A). It is known experimentally that the membrane becomes
stiffer upon transition into Lo phase \cite{Yoon2010}. Such a feature is taken
into account in our model by making the bending modulus order parameter
dependent; $\kappa(\eta) = \kappa_{0} + \eta\mathrm{\Delta}\kappa$.
Here $\kappa_{0}$ is the bending modulus in Ld phase,
$\mathrm{\Delta}\kappa( > 0)$ measures its increment upon ordering.
Thus, the free energy of the membrane fluctuation is a function of
$\eta$, introducing a coupling between the membrane fluctuation and
the order-disorder transition within the membrane.

If one minimizes the individual free energies $f_{FH}$ and $f_{LD}$
independently, one finds two characteristic transition temperatures
$T_{\chi c} = \chi/2$ and
$T_{c}(x) = T^{*}(x) + 2a_{3}^{2}/(9a_{2}'a_{4})$. While the former is the Flory-Huggins critical
temperature marking the onset of standard phase separation, the latter
describes, assuming the homogeneous state with the composition , the
first-order transition temperature from Ld to Lo phase. Our
experimental observation of the transition from homogeneous Ld phase
to Ld-Lo coexistence upon temperature decrease indicates the two
transitions are coupled. This implies the temperature range in
experiment $T_{\chi c} < T \approx T_{c}(x)$, where the standard Flory-Huggins type phase
separation without symmetry reduction is unlikely. To simplify the
analysis, therefore, we assume $T_{\chi c} \ll T \approx T_{c}(x)$: otherwise, two critical
temperatures start to compete, making the topology of phase diagram
complicated \cite{Komura2004}.

\begin{figure}[h]
  \centering
  \includegraphics[width=\columnwidth]{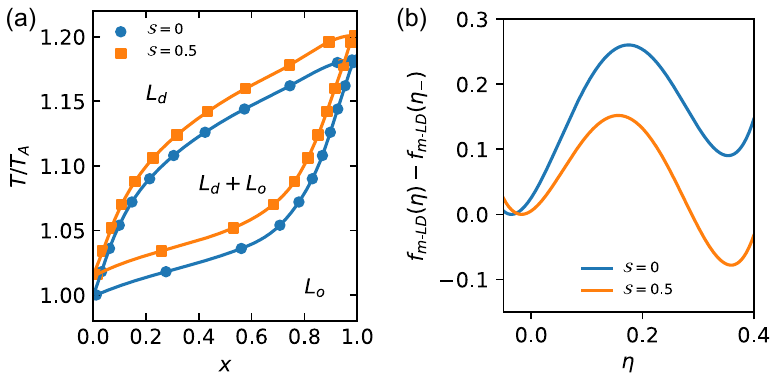}
  \caption{Effect of osmotic tension on miscibility phase diagram of lipid
A and B mixture. For parameters, we adopt typical values for fluid
membrane estimated
in ref. \cite{PhysRevA.40.1025}; $a_{2}' = 150,a_{3} = - 300T_{A},a_{4} = 600T_{A}$, $\frac{\Delta \kappa}{\kappa_{0}} = 3,\frac{T_{B}}{T_{A}} = 0.81$, see also \cite{Komura2004}. We set $\chi = T_{A}/2$ for the Flory-Huggins parameter to
satisfy $T_{\chi c} \ll T_{c}(x)$. (a) Closed loop (blue: $S$ =0,
orange: $S = 0.5$) is phase boundary, which separates the Ld (upper
left) and Lo (lower right) phases. (b) Effect of osmotic tension on the
profile of free energy $f_{LD - m}(\eta,x;\gamma)$ as a function of
order parameter. Plotted is
$f_{LD - m}(\eta,x;\gamma) - f_{LD - m}\left( \eta_{-},x;\gamma \right)\rbrack/T_{A}$,
under the condition $T/T_{A} = 1.1,x = 0.5$, where
$\eta_{-} \approx 0$ corresponds to the (local) minimum point.}
  \label{fig_th:fig4}
\end{figure}

We begin by recalling the phase behavior described by the base free
energy $f_{0} = f_{FH} + f_{LD}$ by letting membrane fluctuation
effect aside \cite{Komura2004}. To obtain the equilibrium state, we first
minimize $f_{LD}(\eta,x)$ with respect to $\eta$, finding the
minimum $f_{LD}^{*}(x) \equiv f_{LD}(\eta^{*},x)$. The location of
minimum $\eta^{*}$jumps from $\eta_{d} = 0$ to
$\eta_{o} = - 2a_{3}/3a_{4}$ at the transition temperature
$T_{c}(x)$. The composition dependence of $f_{LD}^{*}(x)$ thus
exhibits a discontinuity in its first derivative at the transition
composition $x_{c}(T)$, which is determined by solving $T_{c}(x)$ for
$x$. The binodal for order-disorder phase coexistence is then
determined from $f_{0}^{*}(x) = f_{FH}(x) + f_{LD}^{*}(x)$ using the
Maxwell construction.

We now add $f_{m}$ to the above analysis to investigate the role of
the osmotic tension in controlling the phase behavior. We first minimize
$f_{LD - m}(\eta,x;\gamma) = f_{LD}(\eta,x) + f_{m}(\eta;\gamma)$ with
respect to $\eta$, then following the same step as before to find
$f^{*}(x;\gamma) = f_{FH}(x) + f_{LD - m}^{*}(x;\gamma)$ to which
the Maxwell construction can be applied. The result of such analysis is
shown in Fig.~\ref{fig_th:fig4} (a), where the strength of the osmotic tension is
measured by the non-dimensional number
$S \equiv \gamma s_{0}/\kappa_{0}$, demonstrating the osmotic tension
induced shift of the Ld-Lo two-phase region in the phase diagram upward,
i.e., to high temperature side. Thus, the lipid membrane prepared in
homogeneous Ld phase close to the phase boundary will phase-separate
into Ld-Lo coexistence by applying the osmotic pressure in accordance
with experimental observations.

\subsection{Effect of polymer grafting on lipid phase separation}
\label{Graft}
To address the effect of polymer grafting, we extend our model to a
three-component system by introducing a distinction between intact lipid A and
grafted lipid A.
Let $u$ be the fraction of the lipid to which a flexible polymer with
polymerization index $N$ is grafted.
This modifies the Flory-Huggins free energy \eqref{eq:FH_energy} to
\begin{align}
    f^{(g)}_{FH}(u,x;N) = T\left\lbrack u\ln u + (x - u)\ln(x - u) + (1 - x)\ln(1 - x) \right\rbrack + \chi x(1 - x) + U^{(g)}(u;N)
    \label{eq:modifies_FH}
\end{align}
For the excess free energy due to the grafted polymer interaction, we adopt the form (the derivations is presented in Appendix C):
\begin{eqnarray}
U^{(g)}(u;N) = TNu^{2}\  .
\label{U_g_0} 
\end{eqnarray}

\begin{figure}[h]
  \centering
  \includegraphics[width=\columnwidth]{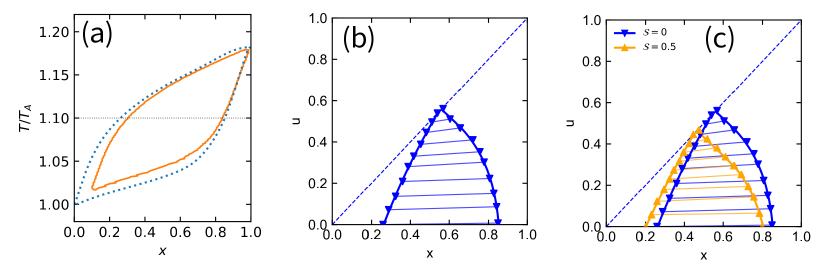}
  \caption{Miscibility phase diagram of three-component mixture (lipid A, grafted
lipid A and lipid B) at constant temperature
$T = 1.1 T_A$ without osmotic tension. The graft chain length is
$N = 45$, corresponding to PEG 2000 used in our experiments. (a) Crowd
point curve under a fixed grafting fraction $u = 0.1$ (orange solid) compared to binodal in original binary model $u=0$ (blue dashed). (b) Binodal in
$x - u$ plane under the fixed temperature $T = 1.1T_{A}$ showing
how the two-phase region shrinks with the increase in the fraction of
grafted lipids. 
(c) Shift of
phase boundary by applying osmotic tension $S = 0.5$. In (b), (c), representative tie lines are drawn.}
  \label{fig_th:fig5}
\end{figure}

Our free energy now reads $f = f^{(g)}_{FH} + f_{LD}+ f_{m}$,
where we assume the effect of grafting on other free energies are minor,
hence, $f_{LD},f_{m}$ are given by Eqs.~\eqref{eq:LD_energy} and ~\eqref{eq:membrane_fluctuation} in the simplest
treatment. The combined effect of membrane fluctuation and the polymer
grafting on the phase diagram is now analyzed from
$f^{*}(u,x;\gamma,N) =f^{(g)}_{FH}(u,x;N) + f_{LD - m}^{*}(x;\gamma)$
through essentially the same step as before. One difference from the
previous binary model is that the phase diagram becomes three
dimensional in three component systems. To better show the effect of the
grafting, we show in Fig.~\ref{fig_th:fig5} (a) a cloud curve for $u = 0.1$, which is
obtained as a collection of the cloud point temperature for each $x$
under a fixed grafting fraction $u = 0.1$. It clearly shows the region
enclosed by the cloud curve is smaller than that enclosed by the binodal
of original binary system, indicating that the grafting tends to
stabilize the homogeneous state. In Fig.~\ref{fig_th:fig5} (b), we show the binodal and
representative tie lines in $x - u$ plane under the fixed temperature
$T = 1.1T_{A}$. Note that $u/x \leq 1$ from the definition of
$u$, thus, only the lower right triangle region makes sense in this
plot. 
\ts{One can see that the tie lines, although almost parallel to the $x$ axis, show a slight upward trend. Such a feature can be understood by expanding the free energy~(\ref{eq:modifies_FH}) with respect to $u$; 
\begin{align}
    \frac{f^{(g)}_{FH}(u,x;N)}{T} =  u\ln u + (x - u)\ln x + (1 - x)\ln(1 - x)  + \chi x(1 - x) + \left(\frac{1}{2x} + N \right)u^2 + \frac{1}{6 x^2} u^3 \cdots
    \label{eq:modifies_FH_expand}
\end{align}
The strength of the effective two-body repulsion is determined by the factor $(1/2x) + N$, which weakens with the increase in $x$.}

Upon addition of the osmotic tension, the phase boundary is shifted to
leftward, i.e., to lower $x$ side, such that Ld homogeneous state may
phase separate (Fig.~\ref{fig_th:fig5} (c)). These results are in accordance with experimental
observations.

\begin{figure}[h]
  \centering
  \includegraphics[width=\columnwidth]{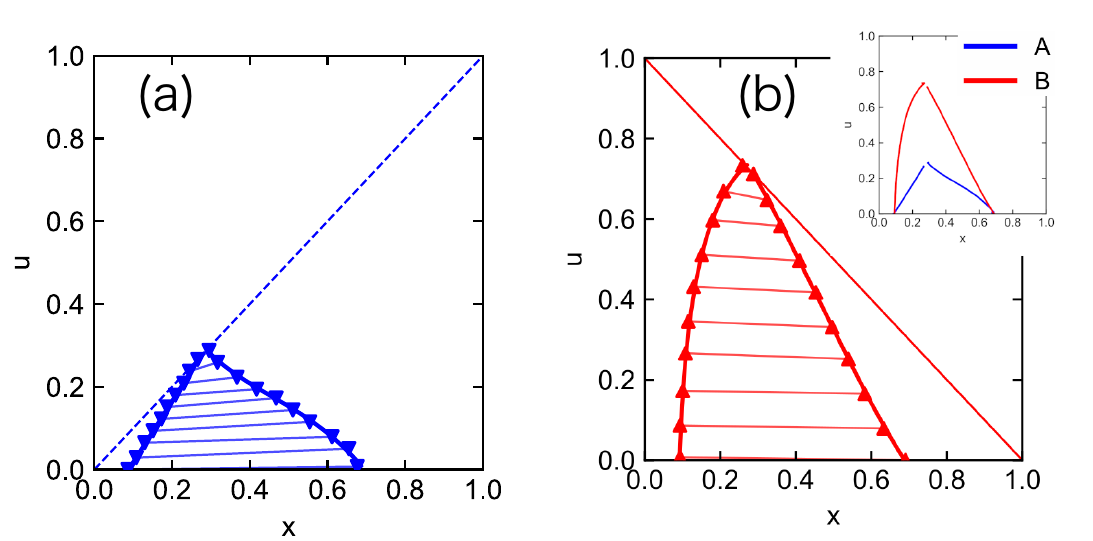}
  \caption{Miscibility phase diagram of three-component mixture showing how the
type of grafted lipids affects the phase behavior. (a) Type A lipids are
grafted. (b) Type B lipids are grafted. In both cases, binodal at
temperature $T = 1.05 T_{A}$ is shown in $x - u$ plane.
Representative tie lines are also depicted. Note that only the lower right triangle region ($u/x \le 1$) in (a) or the lower left triangle region ($u/(1-x) \le 1$) in (b) makes sense from the definition of $u$. In the inset of (b), two binodal curves in (a) and (b) are plotted in the same graph.}
  \label{fig_th:fig6}
\end{figure}

Next, we
repeated the analysis by swapping the type of lipids to which polymers
are grafted. In this case, the Flory-Huggins free energy in Eq.~\eqref{eq:modifies_FH}
reads
\begin{align}
    f^{(g)}_{FH}(u,x;N) = T\left\lbrack x\ln x + u\ln u + (1 - x - u)\ln(1 - x - u) \right\rbrack + \chi x(1 - x) + U^{(g)}(u;N)
    \label{eq:FH_grafted}
\end{align}
\ts{which is obtained by the replacement $x  \leftrightarrow (1-x)$ in Eq.~(\ref{eq:modifies_FH}).}
In Fig.~\ref{fig_th:fig6}, we show two phase diagrams; one for the case with type A
lipid grafted (Fig.~\ref{fig_th:fig6}(a)) and the other for the case with type B lipid grafted (Fig.~\ref{fig_th:fig6} (b)) at
the fixed temperature $T = 1.05 T_{A}$. 
\ts{In both cases, the tie lines are almost horizontal but slightly tilted, the directions of which are opposite. The downward tile in the latter case can be again understood by expanding the free energy ~(\ref{eq:FH_grafted}) with respect of $u$. The coefficient of the two-body repulsion now reads $(1/[2(1-x)] + N)$, which becomes stronger with increasing $x$. }

Comparing these two cases, we find that the phase separation can be suppressed more
effectively when the grafting to the type A lipid. 
Within our framework, this trend could be understood in the following way.
Under the condition of the present analysis, \ts{the composition range of the phase separation is skewed in the smaller $x$ region estimated as $x \in{(0.1,0.7 )}$ in the absence of the grafting, see Figs.\ref{fig_th:fig4}, \ref{fig_th:fig6}. This indicates that the effective two-body repulsion between grafted lipids are more relevant  when grafting to type A (saturated) lipid, hence, leading to the supression of the phase separation.  Since our model does not include the Chol explicitly, the direct comparison with experimental results is not straightforward. It is however interesting to note that the relation between the composition ratio of saturated lipid (DPPC) to unsaturated lipid (DOPC) and the dependence of phase separation suppression tendency on the type of grafted lipid found in our experiments (Fig.~\ref{fig_ex:fig3}) is consistent with the above model prediction.    }

\section{Discussions}
By varying temperature and PEG-lipid concentration, our experiments quantitatively revealed that membrane tension and
grafted-polymer crowding act as competing regulators of membrane phase separation (Figs. ~\ref{fig_ex:fig1} and ~\ref{fig_ex:fig2}).
Furthermore, using two types of PEG-lipid (DP-PEG and DO-PEG), we found that the suppressive effect of crowding on phase separation depends on the type of grafted lipids, consistent with distinct partitioning tendencies of the grafted lipids (Fig.~\ref{fig_ex:fig3}).
In the present study, we focused on a glucose concentration of $\Delta$c=180 mM, where a strong phase-separation response was previously observed \cite{Hamada2011,Wongsirojkul2020,Yamazaki2026}.
The phase-separation response is known to increase with glucose concentration \cite{Hamada2011,Guo2021}. A simple estimate based on Laplace
pressure yields a membrane tension of $\gamma \approx 1$ N/m. However, the actual
$\gamma$ is expected to be lower because pore formation can partially relax membrane stress in highly tense vesicles
\cite{Oglecka2014,evans2003}. The effective tension may therefore be comparable to the critical
tension range of $30 - 130$ mN/m \cite{evans2003}. 
Consistently, we previously observed tension-induced phase separation even at lower glucose concentrations corresponding to an estimated Laplace tension of approximately 50 mN/m \cite{Yamazaki2026}.
Adhesion-induced tension has also been
reported to induce membrane phase separation \cite{Gordon2008,Gunderson2018}. 
In particular, Gunderson et al. reported an increase in miscibility temperature of $5-10 {}^\circ$C \cite{Gunderson2018}, comparable to the shift observed in the present study. 
By contrast, micropipette-aspiration experiments showed a decrease in miscibility temperature ($\approx 0.5 {}^\circ$C) under an applied tension of $\approx 0.3$ mN/m \cite{Portet2012}. Both the applied tension and the resulting temperature shift are smaller than those observed in the present study.
These differences may reflect the manner and magnitude of tension application.
Consistent with this interpretation, a very recent micropipette-aspiration study also reported tension-induced membrane phase separation under appropriate experimental conditions \cite{Kuroyanagi2026}.

Previous studies have demonstrated that membrane crowding suppresses phase separation through steric interactions among membrane-bound proteins and polymer-grafted lipids \cite{Imam2017,Zeno2016,Scheve2013}. 
Imam et al. investigated the effects of polymer molecular weight and partitioning factor on crowding-induced suppression of phase separation \cite{Imam2017}.
Zeno et al. showed that differences in the partitioning of crowding agents between Lo and Ld phases lead to distinct domain-mixing dynamics \cite{Zeno2016}. The different responses observed for DP-PEG and DO-PEG in the present study are consistent with the idea that suppressive effects of crowding depend on which membrane component is coupled to the grafted polymer.

The present model introduces a tension-dependent fluctuation free-energy contribution derived from the membrane partition function. 
We now aim to gain a physical insight on the effect of the osmotic
tension within our theoretical model. Let us expand $f_{m}$ in
$\eta$ to obtain the following expression;
\begin{align}
    f_{LD - m}(\eta,x;\gamma) \approx {- b}_{1}(\gamma)\eta + \frac{b_{2}(x;\gamma)}{2}\eta^{2} + \frac{b_{3}(\gamma)}{3}\eta^{3} + \frac{b_{4}(\gamma)}{4}\eta^{4}
    \label{eq:expression_LD}
\end{align}
Notably, membrane fluctuation effectively introduces a linear field
\begin{align}
    b_{1}(\gamma) = \frac{\pi}{8}\left\lbrack S\ln\left( 1 + S^{- 1} \right) - 1 \right\rbrack\frac{T\mathrm{\Delta}\kappa}{\kappa_{0}}
    \label{eq:expression_LD_linear}
\end{align}
which couples to the order parameter. While coefficients of quadratic
and higher order terms also trail the fluctuation induced shift, their
changes from the original coefficients in Eq.~\eqref{eq:LD_energy} are small in typical
experimental condition,
$b_{2} \approx a_{2}'\left( T - T^{*}(x) \right),b_{3} \approx a_{3},b_{4} \approx a_{4}$
(see Appendix B). Equation~\eqref{eq:expression_LD} indicates the strength of the linear field,
hence, the order-disorder transition temperature $T_{c}(x;\gamma)$ can
be controlled by the osmotic tension, see Fig.~\ref{fig_th:fig4} (b).
This coupling favors the ordered state under tension. Consequently, membrane tension induces a transition from the disordered state to the ordered state (Fig.~\ref{fig_th:fig4}(b)), leading to the formation of ordered domains within a disordered membrane and an upward shift of the coexistence region in the phase diagram (Fig.~\ref{fig_th:fig4}(a)).

Despite the phenomenological nature of our model, it may be interesting to
evaluate the shift in the transition temperature. Using Eq.~\eqref{eq:modifies_FH}, one can
estimate the amount of the osmotic tension induced shift in transition
temperature
$\delta T(\gamma) \approx - \frac{3a_{4}}{{a'}_{2}a_{3}}\left( b_{1}(\gamma) - b_{1}(0) \right)$.
Using typical parameter values for the fluid membrane and experimentally
relevant interfacial tension $S \approx 0.5$ \cite{note}, we find
$\delta T(\gamma) \sim  5$ [K], which is comparable to the experimentally observed shift.

To incorporate polymer grafting, we extended the Flory-Huggins free energy to a three-component mixture with grafted lipids and introduced an additional entropic contribution. 
The resulting phase diagram, obtained by combining this term with fluctuation free energy and the Landau-de Gennes free energy, predicts that crowding narrows the demixed region (Fig.~\ref{fig_th:fig5}(a)).
Fig.~\ref{fig_th:fig5}(c) shows the competition between tension-induced enhancement and crowding-induced suppression.
Furthermore, the model predicts stronger suppression when polymers are grafted to the domain-forming lipid component (Fig.~\ref{fig_th:fig6}), consistent with the experimentally observed difference between DP-PEG and DO-PEG (Fig.~\ref{fig_ex:fig3}).

Gordon et al. treated thermally undulating membranes as a collection of harmonic oscillators and showed that tension- or adhesion-induced confinement suppresses membrane fluctuations, thus favoring phase separation \cite{Gordon2008}.
Uline et al. performed a thermodynamic analysis of the effect of membrane tension on the miscibility temperature without taking into account the membrane fluctuation free energy \cite{uline_phase_2012}.
The present model has provided a phenomenological free-energy framework that explicitly incorporates a fluctuation-mediated free-energy contribution derived from the membrane partition function, and its coupling to the membrane tension could trigger the phase separation of a uniform disordered phase into an order-disorder coexistence through the promotion of the ordering transition. It would be interesting to combine these different approaches to obtain a more systematic understanding of the effect of tension on the phase separation within membranes.

\section{Conclusion}
In conclusion, we have studied osmotic tension-induced lateral phase
separation within fluid lipid membranes containing polymer-grafted
lipids. By combining membrane tension and membrane crowding within the same experimental system, we quantitatively characterized their competing influences on the phase separation.
A simple
theoretical model, which incorporates the lipid order-disorder
transition under the influence of membrane fluctuation, predicts the experimentally observed enhancement of phase separation under osmotic tension.
Our results provide new insight into phase
separation in fluctuating fluid membranes and contribute to a better understanding of the physical mechanisms regulating lateral membrane organization.
The combined experimental and theoretical results provide
a simple physical picture in which phase separation is regulated by the interplay between fluctuation-mediated and crowding-induced free-energy contributions in fluctuating fluid membranes.

\appendix
\section{Free energy of membrane fluctuation under interfacial tension}
To describe the shape fluctuation of lipid vesicles of radius $R$, we neglect the curvature effect, which is a reasonable approximation for giant vesicles in our experiments. We thus consider a fluid membrane of area $L \times L (\sim R^2)$, and introduce the height variable $h(\vec r)$ at ${\vec r} = (x,y)$. 
The effective Hamiltonian of the membrane with the bending modulus $\kappa$ under the interfacial tension $\gamma$ is given by
\begin{eqnarray}
H(\{ h({\vec r})\}) = \int d{\vec r} \left[  \frac{\kappa}{2} \left( \nabla^2 h({\vec r})\right)^2 + \frac{\gamma}{2} \left( \nabla h({\vec r})\right)^2 \right] \label{H_r}
\end{eqnarray}
where the integration is take over the membrane area~\cite{Safran2018}.
Imposing periodic boundary condition, we rewrite Eq.~(\ref{H_r}) in terms of the the Fourier mode ${\tilde h}({\vec q}) \equiv \int d{\vec r} \ h({\vec r})e^{- i{\vec q}\cdot {\vec r}}$;
\begin{eqnarray}
H(\{ {\tilde h}({\vec q})\}) =\frac{1}{ L^2} \sum_{{\vec q}} \ \frac{{\tilde \kappa}(q)}{2} |{\tilde h}({\vec q})|^2
\label{H_q}
\end{eqnarray}
where each component of wave vector ${\vec q} = (q_x, q_y)$ takes discrete values $\{ q_m  b\} = \{ (2 \pi m) / N \}_{m=-N/2, \cdots, N/2}$ with $N = L/b$, and we define the wave number ($q = |{\vec q}|$) dependent modulus ${\tilde \kappa}(q) = \kappa q^4 + \gamma q^2$. The short length scale cut-off $b$ corresponds to the molecular size of lipids.
From this Hamiltonian, we can follow a standard route to perform the Gaussian integral and obtain the partition function~\cite{Safran2018};
\begin{eqnarray}
Z &=&  \prod_{q_y>0} \int d{\tilde h}'({\vec q}) \int d{\tilde h}''({\vec q}) e^{- H(\{ {\tilde h}({\vec q})\})/T}  \\
&=&  \prod_{q_y>0}  \frac{\pi T L^2}{\kappa q^4 + \gamma q^2}
\end{eqnarray}
where ${\tilde h}'$ and ${\tilde h}''$ are real and imaginary part of ${\tilde h}({\vec q})$,  the condition $q_y>0$ accounts for a coupling between  ${\tilde h}({\vec q})$ and ${\tilde h}(-{\vec q})$, and we have omitted an unimportant constant which makes the partition function dimensionless.

The free energy is thus obtained as
\begin{eqnarray}
F = T \sum_{q_y > 0} \left[ \ln{ \left( \gamma + \kappa q^2\right)} + g_0\right] 
\end{eqnarray}
where the term independent of $\kappa$ is lumped up as $g_0= \ln{( q^2/\pi T L^2)}$.
One can evaluate the above summation by replacing it with the integral over a half circle with radius $\pi/b$, which leads to the expression of the free energy per lipid due to membrane fluctuation;
\begin{align}
f_{\rm m}&=\frac{T b^2}{4 \pi} \int_{0}^{\pi/b} dq   \  q  \left[ \ln{ \left( \gamma + \kappa q^2 \right)} + g_0\right]  \nonumber \\
&=\frac{\pi T}{8} \left[ \left( \frac{\gamma s_0}{\kappa} \right) \ln{\left(\frac{\kappa + \gamma s_0}{\gamma s_0} \right)} + \ln{ \left( \kappa + \gamma s_0\right)} \right]+ Const. 
\label{eq:f_m}
\end{align}
where $s_0 = (b/\pi)^2$ measures the average area per lipid molecule, and we keep only terms that depend on $\kappa$, since other terms, collectively denoted as $\it{Const.}$ in Eq.~(\ref{eq:f_m}), are irrelevant as we discuss below.

We take into account the membrane stiffening upon ordering through the order parameter dependent bending modulus; $\kappa (\eta) = \kappa_0 + \eta \Delta \kappa = \kappa_0 (1 + (\Delta \kappa/\kappa_0) \eta)$, where $\kappa_0$ is the modulus in $L_d$ phase, and $\Delta \kappa (>0)$ accounts for its increment upon transition into $L_o$ phase. We expand $f_m(\eta)$ up to the forth order in $\eta$ and combine it with the Landau-de Gennes free energy $f_{\rm{LD}}(x)$ (Eq. ~\eqref{eq:LD_energy} in main text);
\begin{align}
f_{\rm{LD-m}}(\eta, x) &\equiv f_{\rm{LD}}(\eta, x) + f_m (\eta) \nonumber \\
&= -b_1 \eta + \frac{b_2}{2} \eta^2 + \frac{b_3}{3} \eta^3 + \frac{b_4}{4} \eta^4 + O(\eta^5)
\end{align}
with expansion coefficients
\begin{align}
b_1 &= \frac{\pi}{8} \left[  {\mathcal S} \ln{\left( 1 + \frac{1}{{\mathcal S}} \right) } - 1 \right] T \frac{\Delta \kappa}{\kappa_0}  \label{b_1} \\
b_2 &= a_2 + \frac{\pi}{4}\left[ {\mathcal S} \ln{\left( 1 + \frac{1}{{\mathcal S}} \right) } - \frac{2 {\mathcal S}+1}{2({\mathcal S} + 1)}\right] T \left( \frac{\Delta \kappa}{\kappa_0} \right)^2  \nonumber \\
b_3&= a_3  \notag\\
&\mspace{1mu} -\frac{3\pi}{8}\left[ {\mathcal S} \ln{\left( 1 + \frac{1}{{\mathcal S}} \right) } - \frac{6 {\mathcal S}^2 + 9 {\mathcal S} +2}{6({\mathcal S} + 1)^2}\right] T \left( \frac{\Delta \kappa}{\kappa_0} \right)^3  \nonumber \\
b_4&= a_4  \notag\\
&\mspace{1mu} +\frac{\pi}{2}\left[ {\mathcal S} \ln{\left( 1 + \frac{1}{{\mathcal S}} \right) } - \frac{12  {\mathcal S}^3 + 30 {\mathcal S}^2 +22 {\mathcal S} +3}{12({\mathcal S} + 1)^3}\right] T \left( \frac{\Delta \kappa}{\kappa_0} \right)^4  \nonumber
\end{align}
with $a_2=a_2' (T-T^*(x))$, where we introduce a dimensionless number
\begin{eqnarray}
{\mathcal S} \equiv \frac{\gamma s_0}{\kappa_0}
\end{eqnarray}
which measures a relative importance of interfacial tension over bending elasticity at the scale of lipid molecule.
In our experimental conditions, we estimate ${\mathcal S} = 0.4 \sim 0.9$. Together with $\Delta \kappa /\kappa_0 =  O(10^0)$ and $a_i /T= O(10^2)$ (i=2,3,4)~\cite{Komura2004}, we find $|b_i - a_i|/a_i \ll 1$ for $i=2,3,4$.
Therefore, the primal effect of the membrane fluctuation on the intra-membrane phase behavior is the introduction of a linear field $b_1$ that couples to the order parameter $\eta$.

\section{Shift of transition temperature}
In first-order transition, the order parameter jumps from $\eta\simeq 0$ (disordered phase) to $\eta = \eta_{+} >0$ (ordered phase) at the transition temperature $T_c$.
According to the Landau-de Gennes free energy $f_{\rm{LD}}(\eta)$, the  jumps from $\eta=0$ to $ \eta_{+} = -2a_3/(3a_4)$ takes place at $ T_c = T^* + 2 a_3^2/(9 a'_2 a_4)$, at which $f_{\rm{LD}}(0) = f_{\rm{LD}}(\eta_{+})$.
When the effect of membrane fluctuation is taken into account, the profile of $f_{\rm{LD-m}}(\eta)$ is tilted due to the linear field, leading to the change in the transition temperature.

Let ${\tilde T}_c$ be the modified transition temperature with ${\tilde T}_c = T_c + \Delta T$. To evaluate the shift $ \Delta T$ in the transition temperature, we first note the following approximation (see discussion in the preceding section)
\begin{eqnarray}
f_{\rm{LD-m}}(\eta) \simeq -b_1 \eta + \frac{a_2(T,x)}{2}  \eta^2 + \frac{a_3}{3} \eta^3 + \frac{a_4}{4} \eta^4
\end{eqnarray}
with  $a_2(T,x)=a_2' (T-T^*(x))$.
We then find $\Delta f \equiv f_{\rm{LD-m}}(\eta_{+})|_{T=T_c} =-b_1 \eta_{+} $, which is the value of $f_{\rm{LD-m}}$ at a (meta-)stable state $\eta \simeq \eta_{+}$ at $T=T_c$.
The modified transition temperature is to be determined from $f_{\rm{LD-m}}(\eta_{+})|_{T={\tilde T}_c} \simeq 0$, from which we obtain
\begin{eqnarray}
&&\Delta f + \frac{a_2({\tilde T}_c)}{2} \eta_{+}^2 - \frac{a_2(T_c)}{2} \eta_{+}^2 \simeq 0 \nonumber \\
&&\Leftrightarrow \Delta T \simeq - \frac{3 a_4}{a'_2 a_3} b_1 
\end{eqnarray}
Since $b_1$ depends on the interfacial tension, see Eq.~(\ref{b_1}), one can define the shift of the transition temperature due to the interfacial tension;
\begin{eqnarray}
\delta T(\gamma) &\equiv& {\tilde T}_c(\gamma) -  {\tilde T}_c(0) \nonumber \\
&=& -\frac{3 a_4}{a'_2 a_3} (b_1(\gamma) - b_1(0)) \nonumber \\
&\simeq &  -\frac{3 a_4}{a'_2 a_3} \left[ \frac{\pi}{8} {\mathcal S} \ln{ \left( 1 + \frac{1}{{\mathcal S}} \right)} T \frac{\Delta \kappa}{\kappa_0} \right] .
\end{eqnarray}
Using typical parameter values for fluid membranes, cf. we use $a'_2=150, a_3=-300 T_A, a_4=600 T_A$ in our calculation, we find $ -3 a_4/(a'_2 a_3) \simeq 1/25$. Together with ${\mathcal S} \simeq 0.5$ and $\Delta \kappa /\kappa_0 \simeq 3$, we obtain our estimate for the osmotic tension-induced shift in the transition temperature $\delta T (\gamma) \simeq  0.02 T$, which corresponds to the vertical shift of the phase diagram shown in Fig.~\ref{fig_th:fig4} (a) in the main text.  In experiments performed at room temperature, this shift corresponds to $ \sim 5 $ [K] in good agreement with experimental results, see Fig.~\ref{fig_ex:fig2} (c) in the main text.

\section{Free energy with grafted lipids}
To discuss the effect of polymer grafting, let us pick up a fraction $\alpha$ of lipid A, and attach a polymer (with molecular weight $N$)  to the head group of each of these lipids. Now there are three types of lipids; grafted lipid A, normal lipid A, and (normal) lipid B, the composition of these molecules are $u= \alpha x$, $v = (1-\alpha)x$, and $1-x$, respectively under the incompressible condition. 
The Flory-Huggins free energy (per lipid) now reads
\begin{eqnarray}
f_{\rm{FH}}^{(g)} = T \left[ u \ln{u} + v \ln{v} + w\ln{w} \right] + U_{\rm{int}}(u,v) 
\end{eqnarray}
where $w = 1-(u+v) = 1-x$ is the composition of lipid B, and the interaction term is given by~\cite{Deviri2021, Iso2024}
\begin{eqnarray}
U_{\rm{int}}(u,v) = - \chi_{uu}u^2 -\chi_{vv}v^2  -2 \chi_{uv}u v
\end{eqnarray}
with three interaction parameters $ \chi_{uu},  \chi_{vv},  \chi_{uv}$.
We remark that, if there is no distinction between grafted and normal lipid A, hence, $\chi_{uu}=\chi_{vv} = \chi_{uv} (= \chi)$, the above interaction term reduces to $- \chi x^2$, i.e., identical to that of Flory-Huggins free energy $f_{\rm{FH}} $ of binary mixture  aside from unimportant linear term. With some fraction of lipid A grafted,  the interaction between these grafted lipids would feel an increased repulsion $- \chi_{uu} \rightarrow -\chi_{uu} + \Delta \chi_{uu}$ with other interaction parameters unchanged. Therefore, we expect
\begin{eqnarray}
U_{\rm{int}}(u,v)  =  \chi x (1-x)   + \Delta \chi_{uu} u^2
\end{eqnarray}
Let us write the the above excess interaction term as
\begin{eqnarray}
U^{(g)}(u) = \Delta \chi_{uu}(N, v_e) u^{\beta} \label{U_g}
\end{eqnarray}
where the strength of the interaction $ \Delta \chi_{uu}(N, v_e)$ is expected to depend on the graft chain length (molecular weight) $N$, and the excluded-volume parameter $v_e$, which controls the solvent quality in outer membrane space. The assumed quadratic dependence on the concentration ($\beta=2$) may be reasonably expected in the mean-field description (see discussion below). To determine the strength $\Delta \chi_{uu}(N, v_e)$, we now discuss the interaction between the graft chains.

First, we note that $u$ plays the role of grafting density such that $u a^{-2}$ is the number of grafted lipids per unit area of membrane, where $a \simeq \sqrt{s_0}$ is the monomer size of the graft chains. The average distance between two grafted lipids is then $D \simeq a u^{-1/2}$. On the other hand, the size of isolated graft chain is $R_0 \simeq a N^{3/5} (v_e/a^3)^{1/5}$. Comparing these two lengths, one finds a threshold grafting density $u_0 \simeq N^{-6/5} (v_e/a^3)^{-2/5}$~\cite{Alexander1977, Raphael1993}.

In the {\it mushroom regime} $u < u_0$, the free energy contribution (per unit area) due to the interaction among isolated objects with their excluded-area $\sim R_0^2$ is evaluated as $ T R_0^2 (u/a^2)^2$. Transforming to the free energy contribution per lipid, we have $U^{(g)}(u) \simeq T N^{6/5}(v_e/a^3)^{2/5} u^2$. We thus find $\beta=2$ as expected, and $\Delta \chi_{uu}(N, v_e) = T N^{6/5 }(v_e/a^3)^{2/5}$.

In the {\it brush regime} $u > u_0$, one can view each grafted chain subdivided into blobs of size $D$ containing $g$ monomers~\cite{Alexander1977, Raphael1993}. Inside the blob, the chain behaves as isolated chain, thus, $D \simeq a g^{3/5} (v_e/a^3)^{1/5}$. Since the brush is essentially a close packed system composing of mutually repelling blobs, one can write the monomer volume fraction as $\phi \simeq a^3 g /D^3$. From these two relations, one finds $\phi \simeq (a/D)^{4/3}(v_e/a^3)^{-1/3} \simeq u^{2/3} (v_e/a^3)^{-1/3}$ and $g \simeq \phi^{-5/4}(v_e/a^3)^{-3/4} \simeq u^{-5/6} (v_e/a^3)^{-1/3}$. The free energy per graft chain is obtained by assigning thermal energy per blob $F_1 \simeq T (N/g) \simeq T  N (v_e/a^3)^{1/3}u^{5/6}$. Transforming it to the free energy per lipid, we find $U^{(g)}(u) = F_1 \times (\rm{number \  of \ grafted \ lipids}) /(\rm{number \ of \  total \  lipids})$$ \simeq T N  (v_e/a^3)^{1/3} u^{11/6}$. The identified exponent $\beta=11/6$ slightly deviates from, but is still close to the naive expectation $\beta=2$, and $\Delta \chi_{uu}(N, v_e) = T N(v_e/a^3)^{1/3}$.

If the graft density increases and/or the solvent quality decreases, one may enter the regime $u > (v_e/a^3)^2$, in which two-repulsions between monomers is negligibly weak compared to three-body repulsions~\cite{Raphael1993}.  In that case, the chain statistic inside blob is ideal $D \simeq a g^{1/2}$, and repeating the same analysis as above, we find $F_1 \simeq T (N/g) \simeq T  N u$, and $U^{(g)}(u)  \simeq T N u^{2}$. In this regime, we recover $\beta=2$, and the interaction strength is simply proportional to the length of graft chains $\Delta \chi_{uu}(N, v_e) = T N$.

To summarize, the concrete form of the excess free energy due to graft polymer interactions depends on the regime under consideration. There may be other regimes realized by the influence of local rigidity of grafted chains~\cite{Schaefer1980,Grosberg1994,Sakaue2007,Sakaue2018}, or the presence of free chains~\cite{Raphael1993}, which would weaken or screen the excluded-volume interactions between grafted chains. In all cases, however, we expect $\beta \simeq 2$ and $\Delta \chi_{uu}(N, v_e) \simeq T N^{\gamma}$ with $\gamma$ close to unity. In our calculation of the phase diagram, we have adopted a simple form with $\beta=2$ and  $\Delta \chi_{uu}(N, v_e) = T N$ , see Eq.~\eqref{U_g_0} in main text. Finally, we note that the considered excess free energy is entropic in origin.

\section*{Conflicts of interest} There are no conflicts to declare.

\section*{Data availability} The data supporting this study are available from the corresponding author upon reasonable request.

\begin{acknowledgments}
Technical assistance from Ms. Shino Mizuno and Mr. Masaki Takahashi is
greatly appreciated. This work was supported in part by the Japan
Society for the Promotion of Science (JSPS), KAKENHI Grants [20K05447,
24K06976, 23H00369, 24K00602], the Mitani Foundation for Research and
Development, and the Iketani Science and Technology Foundation.
\end{acknowledgments}


\end{document}